%% file: llmcc.tex
\documentclass[letterpaper,twocolumn,10pt]{article}
\usepackage{style/usenix}

\usepackage{tikz}
\usepackage{amsmath}
\usepackage{cleveref}
\usepackage{caption}
\usepackage{subcaption}
\usepackage{graphicx}
\usepackage{xspace}
\usepackage{listings}
\usepackage{tcolorbox}
\usepackage{enumitem}

\crefformat{section}{\S#2#1#3} %
\crefformat{subsection}{\S#2#1#3}
\crefformat{subsubsection}{\S#2#1#3}

\newcommand{\llmcc}{NetGenie\xspace}

\hypersetup{
  pdfauthor={Minghao Xiao, Wenxue Cheng, Ka Ho Mai, Zhixiong Niu, Rui Gao, Ran Shu, Peng Cheng, Yongqiang Xiong},
  pdftitle={NetGenie: Revisit Rule-based Bandwidth Estimation for Real-time Communications via Large Language Models},
  pdfsubject={},
  pdfkeywords={}
}

\begin{document}

\title{NetGenie: Revisit Rule-based Bandwidth Estimation for Real-time Communications via Large Language Models}
\author{%
  \textnormal{Minghao Xiao\textsuperscript{1}\hspace{1.6em}%
    Wenxue Cheng\textsuperscript{2}\hspace{1.6em}%
    Ka Ho Mai\textsuperscript{1}\hspace{1.6em}%
    Zhixiong Niu\textsuperscript{2}}\\[3pt]
  \textnormal{Rui Gao\textsuperscript{2}\hspace{1.6em}%
    Ran Shu\textsuperscript{3}\hspace{1.6em}%
    Peng Cheng\textsuperscript{2}\hspace{1.6em}%
    Yongqiang Xiong\textsuperscript{2}}\\[7pt]
  {\normalfont\small
    \begin{tabular}[t]{@{}l@{\hspace{1.15em}}l@{}}
      \textsuperscript{1}\,Tsinghua University &
        {\footnotesize\ttfamily
          \{xiaomh25, maijh22\}@mails.tsinghua.edu.cn}\\[1pt]
      \textsuperscript{2}\,Microsoft Research &
        {\footnotesize\ttfamily
          \{wenxchen, zhniu, ruigao, pengc, yqx\}@microsoft.com}\\[1pt]
      \textsuperscript{3}\,Broadcom &
        {\footnotesize\ttfamily ran.shu@broadcom.com}
    \end{tabular}%
  }%
}
\date{}
\maketitle

\input{sec/abstract}
\input{sec/introduction}
\input{sec/background}
\input{sec/insight}
\input{sec/design}
\input{sec/evaluation}
\input{sec/related_work}
\input{sec/conclusion}
\bibliographystyle{plain}
\bibliography{llmcc}
\input{sec/appendix}
\end{document}

%% file: sec/abstract.tex
\begin{abstract}
Production real-time communication (RTC) systems favor rule-based bandwidth estimation (BWE) for its interpretability, but adapting these controllers to evolving workloads and networks requires sustained expert effort.
Automating this process requires diagnosing design weaknesses from noisy execution feedback and refining controllers without disrupting effective behavior.

In this paper, we present \llmcc{}, a framework that uses large language models (LLMs) to automate BWE diagnosis and refinement.
The LLM examines execution feedback and existing designs to revise \emph{states} that represent network conditions and \emph{rules} that select the target bitrate.
A single rule set may fail to make good use of the available states.
\llmcc{} therefore evolves states and rules in nested loops: it explores multiple rule designs with the states held fixed, then uses their execution records to refine the states.
Correlations with network ground truth and transmission performance from the evaluator guide these state revisions.
For rule evolution, the LLM uses per-rule statistics and execution samples to identify where rules work well and where they fail.
It uses mutation to address rule weaknesses and crossover to combine complementary rules, resolving overlapping conditions and coordinating priorities.

We evaluate the generated controllers using real WebRTC calls over emulated networks driven by 600 test traces.
The three evaluated \llmcc{} controllers achieve median quality-of-experience (QoE) scores of 0.43--0.50, compared with 0.27 for Google Congestion Control (GCC) and 0.20 for the best controller generated by Codex.
They also achieve higher median video bitrate and lower median frame delay and video freeze ratio than GCC.
\end{abstract}

%% file: sec/introduction.tex
\section{Introduction}
\label{sec:intro}

Real-time communication (RTC) is now a basic building block of modern computing, supporting video meetings~\cite{teams, meet, zoom, voov_meeting, feishu}, online classes~\cite{italki}, cloud gaming~\cite{xcloud, nvidia-now}, and many interactive applications~\cite{vonage}.
To keep these experiences smooth, RTC systems must continuously adapt their sending rate to changing networks.
In practice, a bandwidth estimator (BWE) periodically reads recent delivery signals (e.g., receiving rate, delay, and loss) and selects a target bitrate for upcoming frames.
If it reacts too aggressively, queues build up and users experience freezes and high delay; if it reacts too conservatively, quality stays low even when bandwidth is available.

In production RTC stacks, such as Google's WebRTC~\cite{gcc_code} and Microsoft Teams~\cite{teams}, BWE is predominantly based on \emph{rule-based} control logic.
Such approaches are favored in engineering practice for their interpretability, debuggability, and ease of enforcing safety constraints~\cite{mowgli, meng2020interpreting}: engineers can trace bitrate changes to explicit rules and configure guardrails such as rate-change caps and conservative fallback behaviors.
However, sustaining performance as RTC workloads~\cite{rao2011network, wang2024characterizing, chen2024soda} and network environments~\cite{xu2020understanding, yang2022mobile} evolve requires continued refinement (\cref{sec:moti_bwe}).
Engineers must diagnose performance problems, identify which design choices to change, and check that revisions preserve behavior that already works well.
This reliance on sustained expert effort motivates automating the diagnosis and refinement of rule-based BWE.

Large language models (LLMs)~\cite{achiam2023gpt} offer an opportunity to automate this process.
Modern coding agents can already generate implementations, execute tests, and revise code based on feedback.

To guide automated BWE design, we first revisit existing rule-based algorithms (\cref{sec:moti_designspace}) and identify a common three-layer structure: metric collection, state construction, and rule execution.
Basic \emph{metrics}, such as receiving rate, delay, and loss, summarize recent delivery events and are largely shared across existing algorithms.
\emph{States} transform metric histories into signals that characterize network conditions, while \emph{rules} translate these signals into bitrate decisions through conditions, actions, and an execution order.
We therefore organize the evolving design space around two closely coupled components: how network conditions are represented and how these representations guide rate control.

However, our preliminary experiment with Codex\cite{codex} shows limited exploration of this design space despite access to execution feedback (\cref{sec:llm_challenges}).
Automating BWE design presents two challenges.
The first is \emph{pinpointing problematic design choices from coarse and noisy feedback}.
Poor performance may arise from uninformative states, inappropriate rules, or their interaction, while aggregate quality-of-experience (QoE) scores and large execution logs provide limited guidance on which choices to revise.
The second is \emph{refining designs while preserving and combining existing strengths}.

For example, changing a state's history window can alter its value distribution, making existing rule thresholds inappropriate.
Combining effective rules can also alter their applicability through overlapping conditions and changes in execution order.
Moreover, a revision that improves one scenario may degrade behavior that already works well elsewhere.

We present \llmcc{}, a framework that uses LLMs to automate the diagnosis and refinement of rule-based BWE.
Its analysis tools summarize how states relate to network conditions and transmission performance, and how individual rules behave during execution.
The LLM interprets these summaries alongside existing designs to identify what to change and propose revisions, which the evaluator then tests.
Three principles guide the design.

\textbf{First, nested state and rule evolution accounts for their interdependence.}
A state design should not be judged solely by one rule set, which may fail to use its information effectively.
\llmcc{} therefore holds state construction fixed while exploring and refining multiple rule implementations in an inner \emph{Rules Evolution} loop.
Execution evidence from these implementations then guides state diagnosis and refinement in an outer \emph{States Evolution} loop.
After the states change, a fresh inner loop initializes and evolves rule designs for the revised signals.
Rule evolution thus improves control decisions while providing a more informative basis for state evolution.

\textbf{Second, we use correlations to guide state evolution.}
\llmcc{} maintains a \emph{Correlation Record} that summarizes associations between state trajectories, network ground truth available in the evaluator, and transmission performance.
Comparing these associations across scenarios helps identify signals that may be broadly informative or useful under particular conditions.
The LLM uses this evidence to refine state history windows and transformations and explore complementary signals.
These correlations guide candidate generation, while subsequent evaluation with newly evolved rules checks whether the revised states support better bitrate decisions.

\textbf{Third, genetic rule evolution addresses local weaknesses while preserving and combining existing strengths.}
\llmcc{} represents a controller as a prioritized decision list with a default rule, making individual rules explicit and allowing each bitrate decision to be attributed to the rule that produced it.
It organizes execution evidence by rule and compares rule behavior across scenarios to identify where each rule works well or performs poorly.
These rule-level evaluations guide \emph{mutation}, which targets weaknesses in a rule's conditions or actions, and \emph{crossover}, which combines complementary rules from different designs while coordinating their conditions and priorities.
Each revised controller is evaluated across scenarios to check for improvements and regressions.

We implement \llmcc{} using AlphaRTC\cite{eo2022opennetlab}, a WebRTC-based test platform, and evaluate the generated controllers through real calls over trace-driven emulated networks.
On 600 test traces, the selected \llmcc{} controller outperforms GCC, achieving higher median video bitrate and lower median frame delay and video freeze ratio.

Further experiments show robustness across the three evaluated LLMs and generalization across network datasets.
Ablation studies show that nested evolution, structured feedback, and the rule-evolution operators improve controller performance while reducing the number of LLM conversations.

Our contributions are as follows:
\begin{itemize}
    \item We analyze the design space of rule-based BWE, explaining how states and rules depend on each other and why local changes can cause regressions across scenarios.

    \item We design \llmcc{}, an LLM-based framework that evolves states and rules in nested loops.
    Correlation analysis guides state revisions, while per-rule execution feedback guides rule mutation and crossover.

    \item We implement \llmcc{} with an AlphaRTC-based evaluator and test the generated controllers through real WebRTC calls over emulated networks driven by 600 test traces.
    The three evaluated controllers achieve higher median QoE than GCC and the best controller generated by the Codex baseline.
\end{itemize}

%% file: sec/background.tex
\section{Background and Motivation}
\subsection{Rule-Based BWE in RTC}
\label{sec:moti_bwe}
Rule-based BWE remains widely used in production RTC systems, including Google Congestion Control (GCC)~\cite{gcc} in WebRTC and the Unscented Kalman Filter (UKF)-based controller in Microsoft Teams.
These controllers use explicit rules to interpret network observations (e.g., delay, loss, and throughput) and adjust the target bitrate accordingly.
This white-box structure supports operational predictability and interpretability: engineers can inspect and constrain rate responses, trace unexpected behavior to specific rules, and make targeted fixes.

These controllers embody years of experience in analyzing network behavior and refining control strategies.
However, sustaining performance across diverse and dynamic networks and workloads requires continued refinement as RTC deployments evolve.
Wi-Fi and cellular links experience throughput fluctuations, interference, and handovers~\cite{xu2020understanding, yang2022mobile}, while differences in application usage, device capabilities, and codec configurations shape traffic patterns~\cite{rao2011network, wang2024characterizing, chen2024soda}.
Keeping pace with these changes requires sustained expert effort to diagnose performance problems and refine control strategies.
In our RTC production system, hundreds to thousands of new performance-issue tickets arrive daily, while identifying a shared root cause in BWE and implementing a fix can take months.
This motivates our goal of automating the evolution of rule-based BWE algorithms, enabling iterative design improvements without human intervention.

\subsection{Rule-Based BWE Design Space}
\label{sec:moti_designspace}

To guide automated BWE design, we revisit decades of refinement in rule-based BWE algorithms and identify a relatively stable three-layer structure in their design space: metric collection, state construction, and rule execution.
We examine the design choices and refinement patterns within each layer.

\textbf{Metric Collection:}
The raw input to a BWE algorithm is a sequence of events, such as packet send/receive and BWE updates.
The algorithm should first aggregate these events into metrics that characterize recent network conditions.
Design choices at this layer include which metrics to collect, the metric interval, and the history window.
Across existing BWE algorithms and their versions, we observe a common set of basic metrics, as summarized in Table~\ref{tab:metric_pool}.
However, metric intervals and history windows vary across implementations.

\begin{table}
    \centering
    \small
    \begin{tabular}{|c|p{5.5cm}|}
        \hline
        \textbf{Metric} & \textbf{Description} \\ \hline
        last\_bwe & Last BWE action \\ \hline
        recv\_rate & Average packet receiving rate \\ \hline
        peak\_recv\_rate & Maximum back-to-back receiving rate \\ \hline
        max\_recv\_gap & Maximum inter-arrival gap \\
        \hline
        delay & Average one-way packet delay \\ \hline
        jitter & Average delay variation \\ \hline
        loss\_ratio & Fraction of lost packets \\ \hline
    \end{tabular}
    \caption{Common Metrics used in RTC BWE.}
    \label{tab:metric_pool}
\end{table}

\textbf{State Construction:}
Raw metrics are inherently noisy and highly sensitive to short-term fluctuations, particularly in RTC scenarios where both network conditions and application workloads vary rapidly. BWE algorithms therefore transform metric histories into more stable and decision-relevant states.
Although states vary substantially across BWE algorithms and versions, they follow a common construction process.
Each state term is designed to characterize congestion or available capacity.
It is constructed by applying transformations (e.g., statistical aggregation, smoothing, and trend extraction) to one or more input metrics.
For example, GCC~\cite{gcc} uses a \texttt{delay\_gradient} to indicate congestion trends.
It constructs this state from a history of delay metrics, using first-order differencing and Kalman filtering.

\textbf{Rule Execution:}
BWE algorithms translate the constructed states into bitrate updates through multiple rate-adaptation rules.
Each rule serves a specific control objective and follows a condition--action structure: the condition combines threshold-based predicates over one or more state terms, while the action determines a new target bitrate based on the observed states and predefined constants.
Collectively, these rules form a rule set that must define an execution order to resolve overlapping conditions and a default behavior to cover unmatched conditions, ensuring a single well-defined decision at each control step.
Across algorithms and versions, control strategies evolve by adding, removing, or modifying rules and adjusting their execution order.
For example, GCC's delay-based controller detects overuse, underuse, and normal conditions from delay trends.
Its rate controller reduces bitrate under overuse, holds it during underuse to let queues drain, and can resume increasing it under normal conditions.

\subsection{Challenges in Automating Rule-Based BWE Design}
\label{sec:llm_challenges}
Modern code agents can generate code, run tests, and revise implementations based on feedback~\cite{codex,claude_code,gemini_cli,github_copilot}.
These capabilities make LLM-based agents a promising choice for exploring structural changes to state construction and rule execution, beyond tuning parameters within a fixed design.
We explore automated rule-based BWE design using Codex with GPT-5.5 and the \texttt{xhigh} reasoning setting.
The agent receives a detailed task description and access to an RTC evaluator that returns QoE metrics and raw execution logs.
Using this feedback, the agent iteratively refines candidate BWE algorithms to maximize QoE.
In this experiment, we focus on two wired traces from the FCC dataset~\cite{fcc}, using their mean QoE (Equation~\ref{equ:qoe_score}) as the optimization objective.

\begin{figure}
    \centering
    \includegraphics[width=0.9\linewidth]{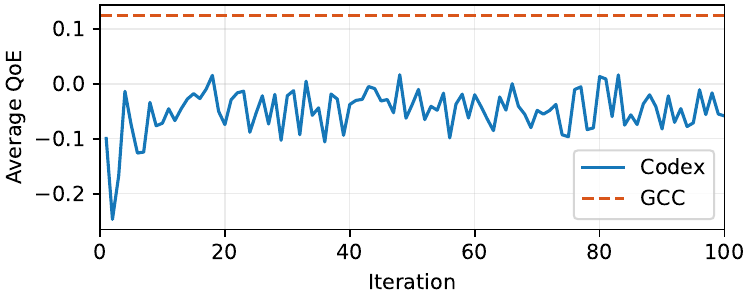}
    \caption{Codex-driven BWE optimization on two traces.}
    \label{fig:codex_qoe}
\end{figure}

We conduct 20 runs of 100 iterations each.
Figure~\ref{fig:codex_qoe} shows the best-performing run, in which even the highest observed mean QoE remains below that of GCC.
Examining the refinement history, we find that the agent produces only 6--9 structurally distinct BWE implementations per run when parameter-only differences are ignored.
Structural changes focus on rule execution, while state construction remains largely unchanged.
These results suggest that automated BWE design requires systematic diagnosis and refinement beyond feedback-driven code revision.

\textbf{Challenge 1. Pinpointing problematic design choices from coarse and noisy feedback.}
BWE diagnosis must account for dependencies among design choices, scenario diversity, and limitations of evaluation feedback.

\textit{Design dependencies:}
BWE design involves interdependent choices in metrics, states, and rules.
Their joint effects on performance make it difficult to identify which choices cause problems.
For example, a state may accurately reflect network conditions, but rules may use it inappropriately.
Poor performance alone cannot distinguish a flawed state from its misuse by rules.

\textit{Scenario diversity:}
Different network conditions and workloads change how design choices affect performance.
This makes it difficult to determine whether performance problems share a common design cause or have scenario-specific causes.

\textit{Feedback limitations:}
Diagnosis is further limited by the available feedback: coarse-grained QoE metrics and raw execution logs.
QoE metrics summarize overall performance but do not show when degradation occurs or which decisions contribute to it.
Raw logs record states, triggered rules, and bitrate actions at every step, but are large and noisy.
Many logged fluctuations arise from normal streaming dynamics and may have little impact on QoE.
This makes it difficult to distinguish routine fluctuations from degradation caused by problematic decisions.

\textbf{Challenge 2. Refining designs while preserving and combining existing strengths.}
Refining BWE designs is complicated by dependencies between states and rules, performance trade-offs across scenarios, and incompatibilities between effective parts of different candidates.

\textit{State--rule dependencies:}
Dependencies between states and rules make local refinement difficult.
Changing a state's window or transformation changes its value distribution and responsiveness.
Existing rule thresholds and actions may then become inappropriate.
Conversely, improving a rule may require information that existing states do not provide.
A change to one part can therefore require changes to the other, with a risk of disrupting behavior that already works well.

\textit{Cross-scenario trade-offs:}
A change that improves one scenario may harm another.
For example, bitrate reductions after loss can relieve congestion but may unnecessarily reduce utilization when loss is caused by wireless transmission errors.
Even a revision targeting a specific scenario may affect others when they trigger the same rules.
These shared rules make it difficult to address scenario-specific problems without losing performance elsewhere.

\textit{Cross-candidate incompatibilities:}
Different candidates may contain effective states or rules, but combining these parts can introduce incompatibilities.
Rules may rely on different state definitions.
Their conditions may overlap or leave parts of the state space uncovered.
Changes in execution order also alter when later rules take effect and may invalidate their assumptions.
As a result, parts that work well in their original candidates may lose their benefits or cause regressions when combined.

%% file: sec/insight.tex
\section{Principles}
To address these challenges, automated BWE design must go beyond generating candidates and evaluating their overall performance.
It requires structured feedback to identify problematic design choices and systematic refinement guided by this feedback to address weaknesses while preserving and combining existing strengths.
We develop the following principles toward this goal.

\subsection{Nested State and Rule Evolution}
Existing BWE algorithms share a common set of basic metrics (Table~\ref{tab:metric_pool}), which can be implemented in advance.
Their intervals and history windows are then configured according to the needs of each state during state construction.

As discussed in the challenges above, state--rule dependencies in BWE design complicate both diagnosis and refinement.
Each BWE design pairs a state design with a rule design, and its performance depends on whether the states distinguish relevant network conditions and whether the rules use them effectively.
The evaluation results show how the rules perform with the given states, but not whether those states could support better decisions under different rules.
States should therefore be assessed using execution evidence from multiple rule sets with the same state definitions, rather than from a single rule set alone.

This motivates nested state and rule evolution, with an outer loop for state construction and an inner loop for rule execution.
In the inner loop, state construction is held fixed while rule execution is iteratively explored and refined to make better use of the available information.
Execution results from multiple rule implementations then guide the diagnosis and refinement of state construction in the outer loop.
After the states change, existing rule conditions and actions may no longer fit the revised signals, so the next inner loop starts with newly initialized rule designs.
Rule evolution thus both improves decisions and provides feedback for state diagnosis, while state evolution provides an information basis for further rule refinement.

\subsection{Correlation-Guided State Evolution}
State construction transforms noisy metrics into signals that reflect network changes and the cumulative effects of earlier actions to guide bitrate decisions.
For example, packet loss may result from congestion caused by earlier aggressive bitrate increases or from wireless transmission errors. The former typically calls for a bitrate reduction, while the latter may not require the same response. Useful state terms should help distinguish these cases: loss ratio and delay trends together can indicate whether loss is accompanied by queue growth.

States can therefore be assessed by whether their changes correspond to changes in 1) network ground truth; and 2) transmission performance, which includes the cumulative effects of earlier actions.
Correlation coefficients computed from the combined execution records quantify these two types of associations, allowing state evaluation to draw on multiple observations rather than isolated fluctuations.
Moreover, comparing correlations across scenarios helps identify which state terms are broadly useful and which may be useful in specific scenarios.
For example, a state term correlated with queueing delay across many scenarios may provide a shared congestion signal, while one correlated with performance mainly in wireless scenarios may be useful for handling those scenarios.

These correlation patterns guide the refinement of candidate state terms. Terms that are informative across scenarios can form a shared basis, while terms useful in specific scenarios can provide additional signals for those cases. Their history windows and transformations can be adjusted to improve how they capture relevant changes, and terms that provide complementary information can be combined. The resulting states should then be evaluated with newly evolved rules to verify that the revised information leads to better bitrate decisions.

\subsection{Genetic Rule Evolution}
A design's overall performance reflects the combined effects of multiple rules across diverse scenarios.
A poorly performing design may still contain effective rules in some scenarios, while a well-performing design may still have local weaknesses.
Rule evolution should therefore examine how individual rules work to address their weaknesses while preserving existing strengths.

To support this analysis and refinement, the rule design needs an explicit representation that allows individual rules to be evaluated, modified, and recombined.
We represent the rule design as a prioritized decision list with a default rule.
Each rule consists of a triggering condition and a bitrate action.
At each decision step, the first matching rule executes; if none matches, the default rule executes.

With this representation, each bitrate decision corresponds to a specific rule, so execution records can be organized by rule.
Examining the triggering states, bitrate actions, and subsequent performance changes helps assess each rule's behavior within a scenario.
Statistical summaries and filtering of per-rule observations help reduce the influence of noise on rule evaluation.
Comparing these observations across scenarios helps distinguish shared problems from scenario-specific limitations and identify where the rule works well.

These rule-level evaluations can further guide rule evolution through mutation and crossover.
Mutation uses rule-level evaluations to identify contexts where a rule performs poorly and guide targeted changes to its conditions or actions, while considering its effective behavior in other contexts.
Crossover selects complementary rules from different candidates based on where they work well and coordinates their conditions and priorities.
Repeated mutation and crossover refine rule conditions, actions, and priorities to address weaknesses while preserving existing strengths.

%% file: sec/design.tex
\section{\llmcc}

\subsection{Overview}
\begin{figure}
	\centering
	\includegraphics[width=0.9\linewidth]{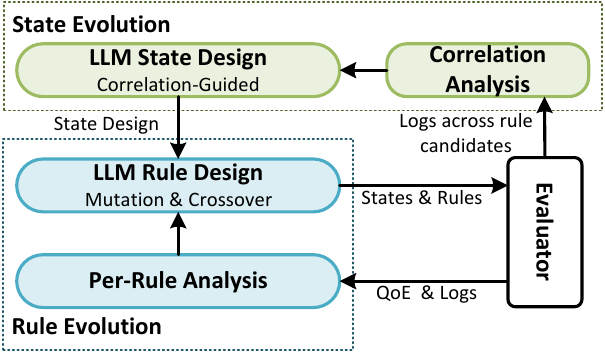}
	\caption{\llmcc framework.}
	\label{fig:llmcc_overview}
\end{figure}

\paragraph{Nested Loops.}
As illustrated in Figure~\ref{fig:llmcc_overview}, \llmcc organizes the design process into two nested loops: state evolution and rule evolution.
Each outer-loop iteration proposes a state design and starts a fresh inner loop, which initializes and refines rule designs while holding the states fixed.
Each rule design, together with the fixed states, forms a complete BWE algorithm.
Per-rule analysis guides rule refinement within the inner loop; after it ends, execution records from all candidates evaluated under the current states guide the next outer-loop state revision.
Each loop terminates when its search budget is exhausted or its best observed performance stops improving.
The framework returns the best BWE candidate found during the search.

\paragraph{Tool--LLM Collaboration.}
To guide design revisions in both loops, \llmcc combines pre-implemented analysis tools with LLM reasoning.
The tools compute per-rule performance breakdowns and correlations between states and both network ground truth and transmission performance, providing structured evidence for design diagnosis.
This evidence does not directly specify how to revise a design.
\llmcc relies on the LLM to interpret the evidence in the context of existing designs, diagnose potential issues, and propose modifications.

\paragraph{Code Template.}
To turn these proposals into executable algorithms, \llmcc provides a code template for the LLM to implement its designs.
The template decomposes the BWE entry point \texttt{get\_bandwidth\_estimation} into \texttt{get\_states} and \texttt{execute\_rules}, corresponding to state and rule evolution, respectively (Figure~\ref{lst:bwe_template}).
The \texttt{get\_states} function constructs states by retrieving network metrics and applying state-specific transformations, such as smoothing and trend extraction.
\llmcc provides a \texttt{record} object that maintains recent packet history and BWE actions and exposes a pre-implemented \texttt{get\_metrics} API, which computes the metrics listed in Table~\ref{tab:metric_pool}.
The LLM specifies metric configurations and implements the transformations used to construct states.
The \texttt{execute\_rules} function implements a prioritized \texttt{if/elif} decision list, where the first matching rule determines the target bitrate.
A final default rule handles cases where no other rule matches.
The template returns state values, the triggered rule name, and the bitrate action for recording and subsequent feedback analysis.

\begin{figure}
\begin{lstlisting}
def get_bandwidth_estimation(self, packets):
	record.add_packets(packets)
	states = self.get_states(record)
	bwe, rule_name = self.execute_rules(states)
	record.add_bwe(bwe)
	return states, bwe, rule_name

def get_states(self, record):
	states={}
	# Enumerate each state by completing specific
	# metrics config and aggregation by LLMs
	states["state0"] = state0_aggregate(
		record.get_metrics(state0_metrics_config))
	...
	return states

def execute_rules(self, states):
	# Priority-ordered if/elif chain:
	# rule0 constraint
	if states["state0"] > 100:
		# rule0 action
		bwe = a * states["state1"] + b
		rule_name = "rule0"
	elif ...
	else:                    # default rule
		bwe = default_bwe
		rule_name = "default"
	return bwe, rule_name
\end{lstlisting}
\caption{\llmcc code template.}
\label{lst:bwe_template}
\end{figure}

\subsection{Rule Evolution}
\label{sec:rules_evolution}

\begin{figure}[t]
	\centering
	\includegraphics[width=1\linewidth]{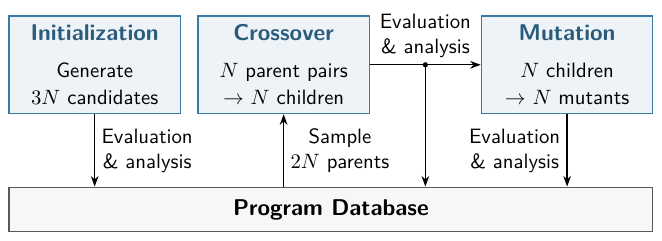}
	\caption{Rule evolution with LLM-driven initialization, crossover, and mutation.}
	\label{fig:RE_overview}
\end{figure}

\paragraph{Loop Overview.}
Figure~\ref{fig:RE_overview} shows the rule evolution loop, which maintains a \texttt{Program Database}.
Each candidate that passes execution checks is evaluated and analyzed, then stored in the database with its performance report.

For each new state design, the loop starts with an empty database.
\llmcc initializes $3N$ candidates from the state definitions.
In each subsequent generation, \llmcc samples $2N$ parents from the database without replacement and randomly pairs them into $N$ groups.
Sampling weights are $w_i=(1+q_i-q_{\min})^3$, where $q_i$ is average QoE across evaluation cases and $q_{\min}=-1$ is a fixed sampling threshold; candidates below this threshold are ineligible.
If fewer than $2N$ candidates meet this threshold, \llmcc terminates the current rule evolution loop and returns control to state evolution.
Crossover produces one child per pair.
After evaluation and analysis, each child is mutated once using its own report, targeting $N$ crossover and $N$ mutation candidates per generation.

By default, we set $N=8$ and terminate the loop after 10 consecutive generations without improvement in the best QoE or after 50 generations, whichever comes first.
It returns the highest-QoE BWE candidate and passes all accumulated execution records to state evolution.

\paragraph{Per-Rule Analysis.}
To analyze each rule's behavior, the tool pools each candidate's execution records across all evaluation cases and groups them by the triggered rule name.
For each rule, it computes the mean, range, and variance of bitrate actions and network metrics (throughput, delay, and loss).
It also records each rule's execution ratio, the fraction of all recorded decisions across these cases in which the rule executes.

To complement these statistics, the tool extracts rule execution segments from windows with unusual performance as anomaly samples.
For each evaluation case, the tool computes throughput, delay, and loss over 11-step sliding windows and standardizes each metric across windows using Z-scores.
For each case, it selects the five largest absolute Z-scores across the three metrics and retains the corresponding windows, including state values, triggered rules, actions, and performance observations.
The selected windows are pooled across cases; each mutation or crossover prompt includes five randomly sampled windows from each parent's report to limit prompt length and noise.

\paragraph{LLM-Guided Mutation and Crossover.}
Each candidate is generated in a fresh LLM chat session with the fixed state definitions and code template.
Initialization generates rules from scratch, whereas mutation and crossover additionally receive one or two parent designs, respectively, and their performance reports to guide revision or integration.

For mutation, the LLM uses per-rule statistics and sampled execution segments to diagnose weaknesses and revise rule conditions, actions, or priorities, including adding or removing rules.
For crossover, it uses both parents' reports to identify effective rules and their applicable conditions, then combines them while resolving overlapping conditions and coordinating priorities.
If a rule candidate fails execution checks, \llmcc retries generation up to five times; a candidate that still fails is discarded without being added to the \texttt{Program Database}.
Appendix~\ref{sec:rule_evolution_prompts} describes the prompts for all three operations and summarizes their shared structure in Figure~\ref{fig:unified_prompt}.

\subsection{State Evolution}
\label{sec:states_evolution}

\paragraph{Loop Overview.}
State evolution maintains a \texttt{Correlation Record} to guide revisions of state definitions across outer-loop iterations.
Starting with an empty record, \llmcc initializes a state design and runs rule evolution with these states fixed.
After the inner loop ends, the correlation analysis tool uses execution records from all candidates evaluated under the current state design to update the record.
The record stores correlations computed across all rule candidates and evaluation cases, along with case-specific correlation coefficients.
The LLM uses the updated record to revise the state definitions, after which \llmcc starts a fresh rule evolution loop.
The record accumulates across iterations to guide subsequent refinements.
By default, the outer loop terminates after 5 consecutive iterations without improvement in the best QoE or after 20 iterations, whichever comes first.
It returns the highest-QoE BWE candidate found across iterations.

\paragraph{Correlation Analysis.}
The tool pools paired state and target observations across all rule candidates and evaluation cases under the current state design, then computes a single Pearson correlation coefficient for each state--target pair.
The targets comprise network ground truth (available capacity, propagation RTT, and inherent packet loss) and transmission performance (throughput, delay, and loss ratio).
The evaluator supplies network ground truth from the evaluation case configuration solely for offline analysis; it is not exposed to the BWE algorithm at runtime.
Transmission performance metrics are collected during evaluation and recorded alongside the state values, triggered rules, and bitrate actions returned by the code template.
Correlations with the former indicate how states reflect underlying network conditions, while correlations with the latter capture associations with transmission performance, including the cumulative effects of earlier actions.
For each target, the record stores state definitions and their pooled correlation coefficients, together with coefficients computed separately for each evaluation case and the corresponding case identifiers.
These associations provide evidence for interpreting state behavior, rather than directly measuring a state's causal contribution to QoE.

\paragraph{LLM-Guided State Refinement.}
The LLM receives the available metrics API and code template; during refinement, it also receives the complete accumulated record, including the target metrics, state definitions, and pooled and case-specific correlation coefficients with their case identifiers.
The prompt asks it to compare each state's intended role with its observed relationships to the target metrics and revise or replace definitions that inadequately capture the intended signal.
Revisions can adjust metric configurations, calculation windows, or state-specific aggregation and transformation methods.
If a generated state implementation fails execution checks, \llmcc retries state generation before starting rule evolution.
Appendix~\ref{sec:state_evolution_prompts} describes the prompts for state initialization and refinement and summarizes their structure in Figure~\ref{fig:states_prompt}.

\subsection{Evaluator}
\label{sec:evaluator}

\paragraph{Testbed.}
We implement the evaluator using AlphaRTC~\cite{eo2022opennetlab}, a WebRTC-based platform that supports customized BWE algorithms through the \texttt{get\_bandwidth\_estimation} interface.
We use two execution modes: a simulator for fast code checks and an emulator for performance evaluation.
The simulator, AlphaRTC Gym, checks candidates for runtime errors and immediately returns error information if execution fails.
Candidates that pass these checks run in real AlphaRTC video calls, with network dynamics emulated using Linux Traffic Control~\cite{linux-tc} according to each evaluation case's configuration.
This emulation measures application QoE with actual media traffic.
The testbed runs on Microsoft Azure VMs, each equipped with 8 logical CPUs (Intel Xeon Platinum~8370C @~2.80~GHz) and 32~GB of RAM.

\paragraph{Cases.}
Each evaluation case pairs a network bandwidth trace with a source video and specifies network parameters such as propagation RTT and inherent packet loss.
The trace controls available capacity over time, while the video provides the media workload for the call.
Trace and video sources and preprocessing are detailed in Section~\ref{sec:experiment_setup}.
\llmcc uses a small yet representative set of evaluation cases to limit evaluation overhead while covering diverse conditions during algorithm search.
We adopt a category-aware random sampling strategy.
Cases are categorized along five aspects: network type (wired, 3G), video content type, RTT regime (low~$<50$~ms, mid~50--100~ms, high~$>100$~ms), bandwidth level (low~$<0.5$~Mbps, mid~0.5--1.5~Mbps, high~$>1.5$~Mbps), and bandwidth change frequency (smooth: intervals between changes $\geq 5$~s; dynamic: intervals $<1$~s).
At the start of each complete \llmcc search, we randomly select 8 cases subject to covering every category within each of the five aspects at least once.
These cases remain fixed throughout all state and rule evolution iterations in that search.

\paragraph{QoE Score.}
For each evaluation case, the evaluator obtains average received video bitrate ($\mathit{BitRate}$, Mbps), video freeze ratio ($\mathit{Freeze}$, \%), and average end-to-end frame delay ($\mathit{Delay}$, ms) from telemetry.
We define the normalized QoE score as:
\begin{equation}
	\mathit{QoE} = \alpha \cdot \frac{\mathit{BitRate}}{1~\mathrm{Mbps}} - \beta \cdot \frac{\mathit{Delay}}{150~\mathrm{ms}} - \gamma \cdot \frac{\mathit{Freeze}}{100\%}
	\label{equ:qoe_score}
\end{equation}
Here 1~Mbps corresponds to the most commonly accepted minimum bitrate for VP8 at 720p resolution~\cite{dawid2022performance}, 150~ms represents a commonly accepted delay tolerance threshold for RTC~\cite{itu-g114}, and 100\% represents freezing throughout the entire call.
We set $\alpha=1$, $\beta=0.25$, and $\gamma=1$ throughout this paper.
The candidate's score is the average QoE across evaluation cases.
This score supports parent sampling, best-candidate selection, and stopping decisions in the evolution loops.

%% file: sec/evaluation.tex
\section{Results}

\subsection{Experimental Setup}
\label{sec:experiment_setup}

All experiments use the same testbed and QoE definition described in Section~\ref{sec:evaluator}.

\noindent\textbf{Test Cases:}
We evaluate \llmcc across diverse network conditions and video content.
Following prior work~\cite{mowgli, pensieve, genet}, we use two real-world network datasets: FCC broadband traces~\cite{fcc} and Norway cellular traces~\cite{norway}.
We additionally use LTE/5G traces~\cite{5g} for the generalization study in \cref{subsec:generalization}.
Table~\ref{tab:trace_summary} summarizes the trace datasets.

\begin{table}[t]
\centering
\footnotesize
\begin{tabular}{l|l|l}
\hline
\textbf{Source} & \textbf{Tag} & \textbf{Gran.}  \\
\hline
FCC~\cite{fcc} & Wired  & 5s  \\
Norway~\cite{norway} & Cellular/3G  & 1s  \\
LTE/5G~\cite{5g} & LTE/5G  & 1s  \\
\hline
\end{tabular}
\caption{Summary of network trace datasets and preprocessing used in our evaluation.}
\label{tab:trace_summary}
\end{table}

We process these datasets into over 3,000 network bandwidth traces, each with a duration of 100~s.

Each trace is randomly paired with one of five 100~s 1080p videos from the BWE Challenge dataset~\cite{bwe_challenge}.
We retain traces with average bandwidth no higher than 6~Mbps, the maximum bitrate of these videos, because higher-bandwidth conditions reveal little difference among BWE algorithms.
This filter applies to average bandwidth rather than individual samples, preserving within-trace variations for evaluating adaptation to bandwidth changes.

Each trace is randomly assigned a round-trip time (RTT) between 10~ms and 150~ms, while the bottleneck queue length is fixed at 50 packets.

We randomly select 600 traces for performance comparison and use the remaining traces for BWE development.
For each \llmcc search, we select 8 evaluation cases from the development set using the sampling procedure in Section~\ref{sec:evaluator} and keep them fixed throughout the search.

\noindent\textbf{Baselines:}
We include established BWE algorithms to assess controller performance and a general-purpose code agent to assess the value of the \llmcc harness:
\begin{itemize}
    \item \textbf{Google Congestion Control (GCC):} a widely deployed rule-based BWE algorithm for real-time video conferencing.
    We use WebRTC's built-in GCC implementation with its default parameters.
    \item \textbf{Online RL:} a reinforcement learning-based BWE controller following Mowgli~\cite{mowgli}; we choose online RL because, like \llmcc, it learns through direct interaction with the emulator.
    Implementation details are provided in Appendix~\ref{sec:online_rl}.

    \item \textbf{Codex Agent:} a general-purpose code agent~\cite{codex} connected to the same evaluator described in Section~\ref{sec:evaluator}, but receiving only QoE and raw execution logs as feedback.
\end{itemize}
\renewcommand{\dbltopfraction}{0.65}
\begin{figure*}[t]
\centering
\captionsetup[subfigure]{skip=3pt}
\begin{subfigure}[t]{0.485\textwidth}
    \includegraphics[width=1\linewidth]{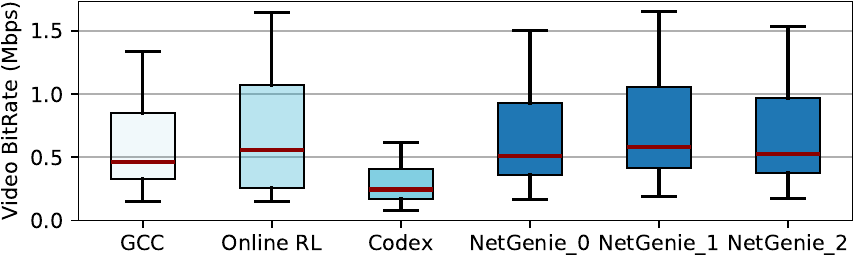}
    \caption{Video BitRate}
\end{subfigure}
\hfill
\begin{subfigure}[t]{0.485\textwidth}
    \includegraphics[width=1\linewidth]{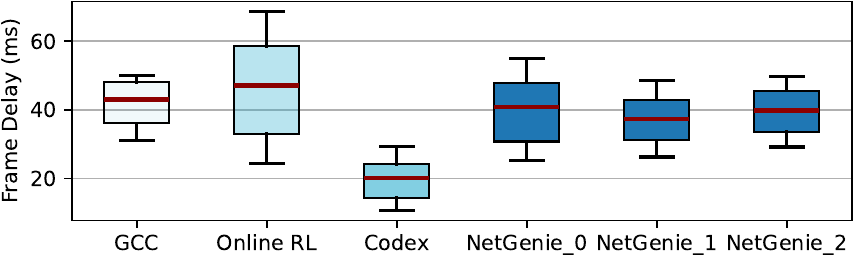}
    \caption{Frame Delay}
\end{subfigure}
\par\medskip
\begin{subfigure}[t]{0.485\textwidth}
    \includegraphics[width=1\linewidth]{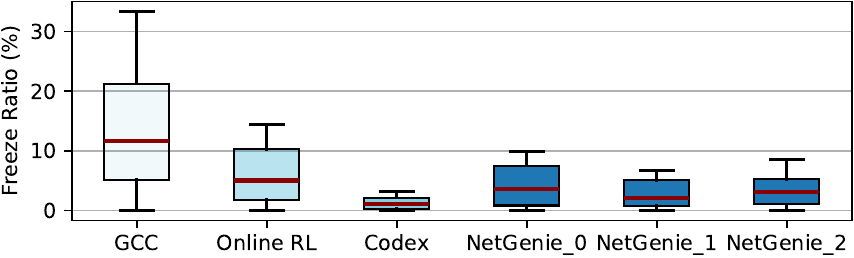}
    \caption{Video Freeze Ratio}
\end{subfigure}
\hfill
\begin{subfigure}[t]{0.485\textwidth}
    \includegraphics[width=1\linewidth]{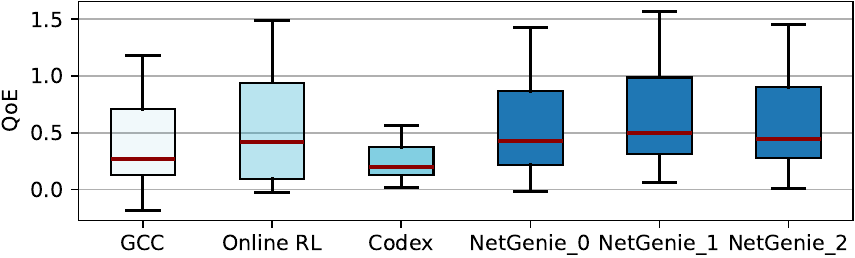}
    \caption{QoE score}
\end{subfigure}
\caption{Performance on the test traces. \llmcc outperforms GCC and achieves average performance comparable to Online RL, with lower variability across traces. Whiskers indicate the P10--P90 range.}
\label{fig:eval_overall}
\end{figure*}
\begin{figure*}[t]
    \centering
    \captionsetup[subfigure]{skip=3pt}
    \begin{subfigure}{1\linewidth}
        \includegraphics[width=0.32\linewidth]{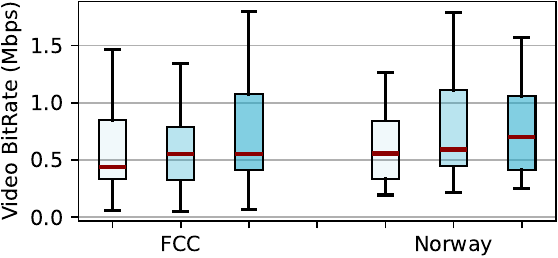}
        \hfill
        \includegraphics[width=0.32\linewidth]{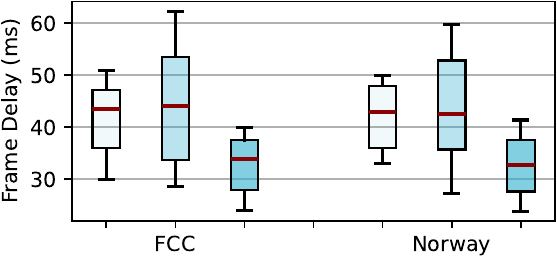}
        \hfill
        \includegraphics[width=0.32\linewidth]{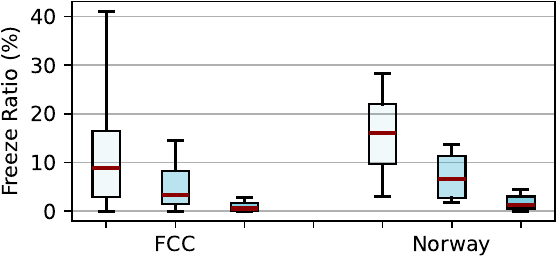}
        \caption{Breakdown by dataset.}
        \label{fig:breakdown_dataset}
    \end{subfigure}
    \par\medskip
    \begin{subfigure}{1\linewidth}
        \includegraphics[width=0.32\linewidth]{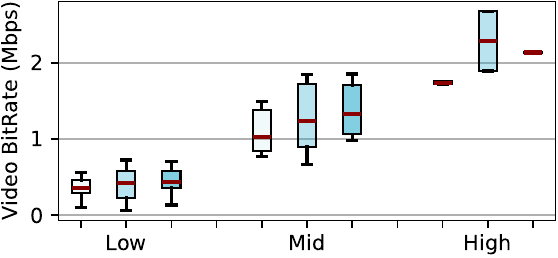}
        \hfill
        \includegraphics[width=0.32\linewidth]{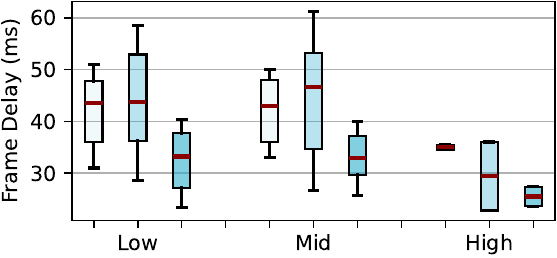}
        \hfill
        \includegraphics[width=0.32\linewidth]{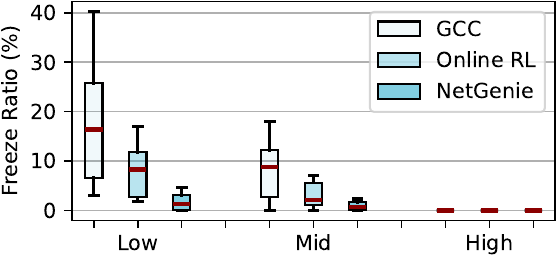}

        \caption{Breakdown by bandwidth.}
        \label{fig:breakdown_bandwidth}
    \end{subfigure}
    \caption{Performance of a \llmcc-generated algorithm across network datasets and bandwidth regimes. Whiskers show P10--P90.}
\end{figure*}
\noindent\textbf{LLM Choice in \llmcc:}
We evaluate \llmcc with GPT-5.5, GPT-4o, and the open-weight Llama-3.1-70B.
For GPT-5.5, we set \texttt{reasoning.effort=high}.

\subsection{Overall Performance}

We use GPT-5.5 as the default LLM.
For the Codex agent, we conduct 20 runs of 100 iterations each and report the best-performing BWE algorithm across all runs.
For \llmcc, we conduct 20 runs and report the worst-performing (\llmcc{}\_0), best-performing (\llmcc{}\_1), and median-performing (\llmcc{}\_2) BWE algorithms returned across these runs.

\noindent\textbf{Main Results.}
Figure~\ref{fig:eval_overall} compares the performance distributions of GCC, Online RL, the Codex agent, and three \llmcc-generated algorithms across all test traces.
The Codex agent fails to produce a competitive BWE algorithm: although it yields low frame delay and freeze ratio, it does so by increasing the sending rate too slowly, resulting in the lowest median bitrate (0.25~Mbps) and median QoE (0.20) among all evaluated methods.
In contrast, all three \llmcc-generated algorithms achieve a favorable balance across the metrics.
Their median bitrates range from 0.51 to 0.58~Mbps, compared with 0.46~Mbps for GCC, while their median frame delays (37.39--40.69~ms) and freeze ratios (2.02\%--3.60\%) remain below those of GCC (43.00~ms and 11.68\%, respectively).
This consistency is reflected in median QoE scores of 0.43--0.50, compared with 0.27 for GCC and 0.42 for Online RL; even the worst-performing \llmcc algorithm remains comparable to Online RL.
Moreover, all three \llmcc algorithms have shorter upper tails than Online RL: their P90 frame delays range from 48.47 to 56.46~ms, versus 68.65~ms, and their P90 freeze ratios range from 7.29\% to 10.97\%, versus 15.34\%.
These results show that \llmcc reliably generates BWE algorithms that improve on GCC and match or outperform Online RL without sacrificing bitrate to obtain low delay and freeze ratio.

\noindent\textbf{Breakdown by network dataset.}
For the following breakdown analyses, we use \llmcc{}\_1 as the representative \llmcc-generated BWE algorithm.
We first examine its performance on FCC and Norway traces (Figure~\ref{fig:breakdown_dataset}).
Across both datasets, \llmcc achieves the lowest video freeze ratio while maintaining comparable or higher bitrates.
On the FCC dataset, \llmcc matches the median bitrate of Online RL (0.55~Mbps) and achieves a higher P90 bitrate (1.81~Mbps vs.\ 1.36~Mbps).
Its median freeze ratio is 0.54\%, compared with 8.88\% for GCC and 3.31\% for Online RL.
On the Norway dataset, \llmcc achieves a median bitrate of 0.70~Mbps, compared with 0.59~Mbps for Online RL.
Its P75 freeze ratio is 3.00\%, compared with 11.35\% for Online RL.

\noindent\textbf{Breakdown by bandwidth.}

Using the same \llmcc{}\_1 algorithm, we further categorize the test traces into low ($<0.5$~Mbps), medium (0.5--1.5~Mbps), and high ($>1.5$~Mbps) bandwidth volumes to evaluate adaptability (Figure~\ref{fig:breakdown_bandwidth}).
In the low- and medium-bandwidth regimes, \llmcc achieves median bitrates of 0.43~Mbps and 1.33~Mbps, respectively, compared with 0.42~Mbps and 1.24~Mbps for Online RL.
For low-bandwidth traces, its P75 freeze ratio is 3.05\%, compared with 25.74\% for GCC and 11.75\% for Online RL.
In the high-bandwidth regime, Online RL achieves a slightly higher peak bitrate, whereas \llmcc shows little bitrate variation: its median, P75, and P90 values are all approximately 2.14 Mbps.
\llmcc also maintains zero freeze ratio in this regime.

\begin{figure*}[t]
    \centering
    \begin{minipage}[t]{0.285\linewidth}
    \vspace{0pt}
    \centering
    \includegraphics[width=1\linewidth]{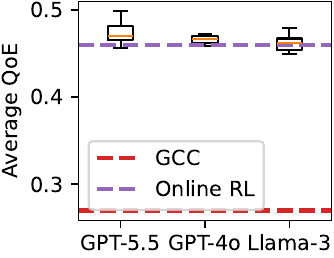}
    \caption{Robustness across LLMs, showing P10--P90 over ten runs.}
    \label{fig:robustness_llms}
    \end{minipage}
    \hfill
    \begin{minipage}[t]{0.685\linewidth}
    \vspace{0pt}
    \centering
    \nextfloat
    \begin{subfigure}{0.47\linewidth}
        \includegraphics[width=1\linewidth]{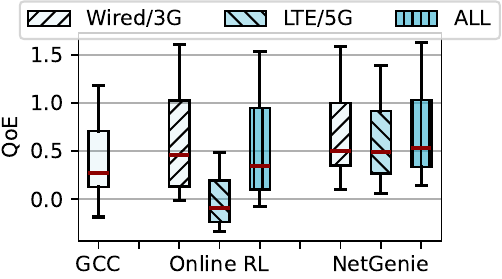}
        \caption{Test on Wired/3G.}
    \end{subfigure}
    \hfill
    \begin{subfigure}{0.47\linewidth}
        \includegraphics[width=1\linewidth]{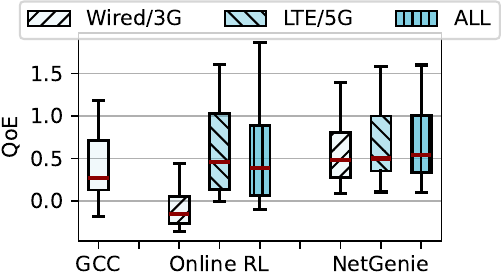}
        \caption{Test on LTE/5G.}
    \end{subfigure}
    \caption{Evaluation of \llmcc generalization capability across different training datasets on distinct network environments. Whiskers show P10--P90.}
    \label{fig:rubustness_trainset}
    \end{minipage}
\end{figure*}
\subsection{Robustness}

To examine the robustness of \llmcc, Figure~\ref{fig:robustness_llms} illustrates the distribution of the average QoE achieved by the generated algorithms across ten runs for each of the three LLMs.

First, regardless of the underlying LLM, \llmcc can consistently generate high-quality algorithms, achieving average QoE that outperforms GCC and Online RL.
Performance positively correlates with model capability.
GPT-5.5 produces the best-performing algorithm, achieving the highest average QoE (0.50) by leveraging its strong reasoning ability. By comparison, GPT-4o attains a best average QoE of 0.47, whereas the open-weight Llama-3.1-70B remains highly competitive with a best average QoE of 0.48.
These results indicate that \llmcc is robust and effective across diverse foundation models across runs, exhibiting low performance variance and strong reproducibility.

Second, when utilizing the same LLM, \llmcc demonstrates consistently low performance variance across runs learned from different sets of evaluation cases.
For GPT-5.5, the average QoE ranges from 0.46 (worst case) to 0.50 (best case), while GPT-4o shows an even tighter range between 0.46 and 0.47.
The open-weight Llama-3.1-70B also demonstrates stable performance, with average QoE varying from 0.45 to 0.48.
Notably, even the worst-performing generated algorithm achieves an average QoE comparable to Online-RL (0.46).
This robustness is non-trivial: in each run, \llmcc randomly samples 8 evaluation cases from a pool of 2,400 development traces, while ensuring coverage of all categories across the five aspects.
The results confirm that \llmcc is largely insensitive to the sampled evaluation cases, requiring only that the essential patterns be presented rather than comprehensive coverage.

\begin{table*}
\footnotesize
\centering
    \begin{tabular}{|c|c|c|c|c|c|}
        \hline
        &
\multicolumn{2}{c|}{\textbf{Conversations}} &
\multicolumn{3}{c|}{\textbf{Tokens}} \\
\textbf{LLM} & \multicolumn{2}{c|}{\textbf{(Valid/Invalid)}} &
\multicolumn{3}{c|}{\textbf{(Input/Output)}} \\

    \cline{2-6}
         & States & Rules & States & Rules Crossover & Rules Mutation \\
    \hline
    GPT-5.5 & 2.2 / 0 & 303 / 11 & 6737 / 8201  & 13523 / 10293  & 10232 / 8872   \\
    \hline
    GPT-4o & 3.1 / 0 & 431 / 72 & 6521 / 5233  & 13295 / 8974  & 9748 / 7521  \\
    \hline
    Llama-3 & 3.7/0.1 & 517 / 86 & 6572 / 4792  & 13128 / 9820  & 8829 / 7367  \\
    \hline
    \end{tabular}
    \vspace{2mm}
    \captionof{table}{LLM efficiency: Average LLM conversations per run and average token cost per conversation.}
    \label{tab:overhead}
\end{table*}

\begin{figure*}
    \begin{subfigure}{0.32\linewidth}
        \includegraphics[width=1\linewidth]{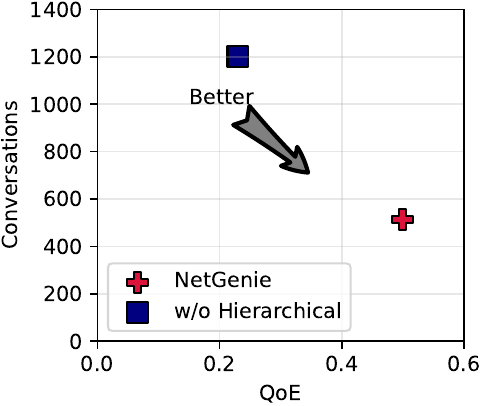}
        \caption{Evolutionary Control}
        \label{fig:ablation_loop}
    \end{subfigure}
    \hfill
    \begin{subfigure}{0.32\linewidth}
        \includegraphics[width=1\linewidth]{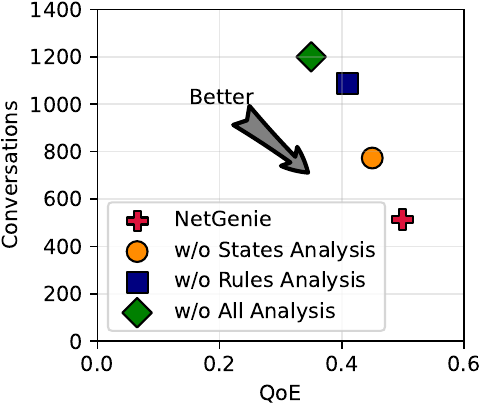}
        \caption{Evaluation Results Analysis}
        \label{fig:ablation_feedback}
    \end{subfigure}
    \hfill
    \begin{subfigure}{0.32\linewidth}
        \includegraphics[width=1\linewidth]{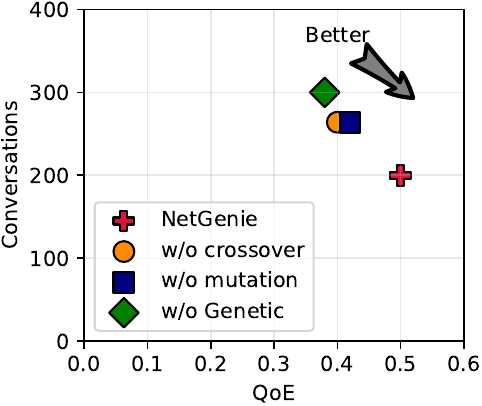}
        \caption{Genetic Operators in Rules Evolution}
        \label{fig:ablation_genetic}
    \end{subfigure}
    \caption{Ablation results for different evolutionary control, feedback analysis, and genetic components. Markers denote average QoE across test traces. \llmcc design achieves the best efficiency-effectiveness tradeoff.}
\end{figure*}

\subsection{Generalization}
\label{subsec:generalization}

We evaluate the generalization capability of \llmcc by extending the network traces to include additional datasets captured on LTE and 5G networks~\cite{5g}.
We regenerate algorithms using LTE/5G traces and the whole dataset including both Wired/3G and LTE/5G, and compare them with prior algorithms on Wired/3G and LTE/5G test traces.
Results are shown in Figure~\ref{fig:rubustness_trainset}.

\noindent\textbf{Algorithms on unseen datasets.}

\llmcc demonstrates exceptional stability across unseen scenarios (median QoE 0.48--0.54). The performance degradation is minimal: the algorithm trained on LTE/5G achieves a median QoE on Wired/3G comparable to the algorithm trained directly on Wired/3G, with only a moderate P90 QoE decrease from 1.67 to 1.43.
These results indicate that \llmcc generalizes well beyond its training distribution, avoiding general performance collapse observed in online RL methods.

\noindent\textbf{Adaptiveness across diverse scenarios.}
\llmcc exhibits strong adaptiveness across a wide spectrum of network traces.
Algorithms learned in combined scenarios achieve performance comparable to those trained in single scenarios, which indicates a strong capability of \llmcc to combine rules from multiple scenarios.

Evaluated on Wired/3G traces, the algorithm trained on the combined scenarios yields a median QoE of 0.53 and P90 of 1.64, closely matching the model trained solely on Wired/3G (0.50 and 1.67, respectively).
This result shows that incorporating heterogeneous scenarios does not dilute performance on individual domains.

\subsection{LLM Efficiency}
Table~\ref{tab:overhead} summarizes the LLM interaction overhead of \llmcc across ten runs.

We distinguish conversations that produce runnable algorithms from those that result in compilation or runtime errors.
Token counts include code generation, auxiliary prompts, and explanatory content.

\noindent\textbf{Required Conversations.}
Each candidate algorithm generated by \llmcc must be evaluated through trace-driven execution.
As a result, the total number of LLM conversations directly determines the number of evaluations and constitutes the core system bottleneck.
Reducing conversations therefore leads to fewer evolutionary iterations and substantially lower end-to-end cost.
Across all evaluated models, GPT-5.5 requires the fewest total conversations and exhibits the lowest invalid-generation rate (3.5\%).
This fast convergence reflects its stronger reasoning capability during Rules Evolution, allowing \llmcc to reach runnable and effective algorithms with significantly fewer iterations.
In contrast, GPT-4o and Llama-3.1-70B require more conversations, but still maintain stable behavior, indicating that \llmcc remains broadly manageable across different LLMs.
Overall, faster-converging models translate directly into fewer evaluations and lower system overhead.

\noindent\textbf{Token Cost.}
While the number of conversations differs across LLMs, the per-conversation token cost remains relatively consistent.
Across the three stages, GPT-5.5 incurs the highest combined per-conversation token usage at 57.9k tokens per conversation, whereas GPT-4o and Llama-3 consume 11.3--12.7\% fewer tokens (50.5--51.3k).
This difference is primarily due to output verbosity rather than code synthesis, as reflected by higher output-to-input token ratios (0.90 for GPT-5.5 vs.\ 0.74--0.77 for others).
The stage-level breakdown shows that rule crossover dominates per-conversation token consumption (22.3--23.8k tokens per conversation), followed by rule mutation (16.2--19.1k), while States Evolution contributes the least (11.4--14.9k).
These results indicate that overhead differences are driven mainly by natural-language reasoning rather than code generation itself.

\subsection{Ablation Studies}
\textbf{Evolution Control.}
We evaluate the impact of hierarchical evolutionary control by ablating the separation between States Evolution and Rules Evolution.
\llmcc employs a hierarchical design with two coordinated evolutionary loops, while the ablated variant collapses both processes into a single loop without distinguishing states from rules.
Both configurations are evaluated under the same budget of 1200 LLM conversations.
As shown in Figure~\ref{fig:ablation_loop}, removing the hierarchical controller leads to substantial degradation: the average QoE drops from 0.50 to 0.23, and the required number of conversations increases from 513 to the maximum budget of 1200.
This demonstrates the necessity of hierarchical evolutionary control for efficient convergence.

\noindent\textbf{Evaluation Results Analysis.}
Both states and rules evolution in \llmcc incorporate an analysis module that aggregates extensive raw evaluation outputs into structured feedback to guide subsequent optimization.
We ablate this component by removing the structured analysis and relying solely on a scalar QoE signal.
As shown in Figure~\ref{fig:ablation_feedback}, eliminating state analysis reduces average QoE from 0.50 to 0.45 and increases required conversations from 513 to 773, while removing rule analysis further degrades QoE to 0.41 with 1,087 conversations.
Disabling all analysis tools leads to the worst performance, with QoE dropping to 0.35 and the optimization exhausting the 1,200-conversation budget.
These results show that structured feedback is essential for efficient convergence, as it enables informed and guided evolutionary progression.

\noindent\textbf{Genetic Operators in Rules Evolution.}
We conduct an ablation study that removes crossover, mutation, or both, while restarting \texttt{Rules Evolution} from identical best initial states to ensure fair comparison.
The results are summarized in Figure~\ref{fig:ablation_genetic}.
\llmcc achieves the best performance, with an average QoE of 0.50 and convergence within 200 conversations.
Removing crossover degrades performance to an average QoE of 0.40 and increases the required conversations to 264, while removing mutation results in an average QoE of 0.42 with the same convergence cost. When both operators are removed, performance further drops to an average QoE of 0.38 and requires up to 300 conversations to converge.
These results demonstrate that both crossover and mutation are critical for effective and efficient rule optimization, and their combination is essential for achieving higher QoE with fewer LLM conversations.

%% file: sec/related_work.tex
\section{Related Work}

\textbf{Learning-based RTC Optimization.}
Recent research has increasingly leveraged AI to automate RTC improvements.
For bandwidth estimation, Reinforcement Learning (RL) based approaches have become increasingly prevalent, including online methods such as R3Net~\cite{r3net}, OnRL~\cite{onrl}, and Loki~\cite{loki}, alongside offline methodologies like Streetwise~\cite{streetwise} and Mowgli~\cite{mowgli}.
However, these data-driven models can exhibit poor generalization ability and typically function as black boxes without interpretability. As a result, they may encounter unpredictable significant performance degradation for real-world productions.

\noindent\textbf{LLMs for Network Systems.}
Although LLMs have demonstrated promising results in network management~\cite{sigcomm25_netmanage}, configuration translation~\cite{prosper}, and diagnosis~\cite{sigcomm25_failure}, their application to network algorithm design remains relatively early-stage.
Pioneering efforts such as NADA~\cite{nada, nada_cc} employ an open-loop paradigm, relying solely on raw LLM reasoning to synthesize candidates.
However, this lack of structured feedback makes it difficult to efficiently explore complex design spaces.
Conversely, \llmcc introduces a closed-loop evolutionary framework that utilizes quantitative feedback to guide the LLM toward targeted and efficient optimization.

\noindent\textbf{Advanced LLM Methods.}
Recent systems combine LLM-based program generation with evaluators and evolutionary selection.
FunSearch~\cite{romera2024mathematical} iteratively samples program variations and retains high-scoring programs, while AlphaEvolve~\cite{novikov2025alphaevolve} extends this approach with an evolutionary coding agent and evaluator ensemble for scientific and algorithmic discovery.
Simultaneously, autonomous agent frameworks~\cite{yao2022react, shinn2023reflexion, wang2023voyager} employ dynamic reasoning and planning to address open-ended tasks, where agents perceive environments, make decisions, and execute actions iteratively.
These general methods provide powerful search and planning mechanisms, but their evaluator feedback does not by itself identify how individual BWE states and rules contribute to performance across diverse network scenarios.

\noindent\textbf{Distinction from LLM-driven code-evolution frameworks.}
\llmcc differs from general program-evolution frameworks in two respects.
First, it decomposes rule-based BWE design into coordinated state and rule evolution rather than evolving a controller as a single program.
Second, it transforms execution records into design-attributed evidence: correlations guide state diagnosis, while per-rule statistics and selected execution segments guide rule refinement.
Within rule evolution, mutation targets weaknesses in a candidate's rules, and crossover combines complementary rules from different candidates while resolving their conditions and priorities (\cref{sec:rules_evolution}).
Thus, \llmcc uses LLM-guided evolution within a BWE-specific design structure and grounds each refinement in evidence about the design component being changed.

%% file: sec/conclusion.tex
\section{Conclusion}

This paper presents \llmcc, a framework for developing rule-based RTC BWE algorithms driven by LLMs. By decoupling the design space into states and rules, and utilizing structured feedback, \llmcc addresses the scalability limits of manual engineering. Our evaluation confirms that \llmcc synthesizes high-performance and high-reliability algorithms across diverse network scenarios, demonstrating how LLMs can modernize critical systems while preserving the safety and predictability inherent to rule-based designs.

%% file: sec/appendix.tex
\appendix
\section{Prompts for Rule Evolution}
\label{sec:rule_evolution_prompts}

\subsection{Prompt Templates}
The rule evolution prompt consists of three parts: task context, operation-specific instructions, and required output.
The task context and output requirements are shared across initialization, crossover, and mutation; the supplied parent designs and operation-specific instructions differ.
We summarize the prompt structure below.

\paragraph{Part 1: Task Context.}
The prompt supplies the fixed state definitions from the current state evolution iteration and the \texttt{execute\_rules} function template and requirements.
The generated function implements a prioritized decision list with a final default rule, as described in Figure~\ref{lst:bwe_template}.

\paragraph{Part 2: Operation-Specific Instructions.}
\begin{itemize}[leftmargin=*]
    \item \textbf{Initialization (exploration):}
    No parent design is supplied. The LLM is instructed to propose a new rule design from scratch using the given states, encouraging exploration of different rule conditions and actions.
    \item \textbf{Crossover (integration):}
    The prompt supplies two parent designs and their performance reports. The LLM is instructed to identify effective rules and their applicable conditions, then combine them into a new decision list while resolving overlapping conditions and coordinating rule priorities.
    \item \textbf{Mutation (diagnosis):}
    The prompt supplies one parent design and its performance report. The LLM is instructed to assess the design's strengths and weaknesses using per-rule statistics and anomaly samples, then revise suboptimal logic through changes to rule conditions, actions, or priorities, including adding or removing rules.
\end{itemize}
For mutation and crossover, five anomaly samples are randomly selected from each parent's pooled report for inclusion in the prompt.

\paragraph{Part 3: Required Output.}
The prompt requests a structured output in the following order:
\begin{enumerate}[leftmargin=*]
    \item \textbf{Design insights:} the overall design principles and their rationale.
    \item \textbf{State-space partition:} how the rule conditions and priorities divide the input space into disjoint execution regions.
    \item \textbf{Rule specifications:} each rule's motivation, condition, action, and priority.
    \item \textbf{Code implementation:} the complete \texttt{execute\_rules} function.
\end{enumerate}
This structure makes the proposed design explicit before code implementation.

\begin{figure}
    \centering
    \begin{tcolorbox}[
        colback=gray!5,
        colframe=black,
        title=\textbf{Rules Evolution Prompt},
        fonttitle=\bfseries,
        boxrule=0.8pt,
        arc=2mm,
        left=4pt, right=4pt, top=4pt, bottom=4pt
    ]
    \small
    \textbf{\textsf{Part 1: Task Context}}
    \begin{enumerate}[leftmargin=*, itemsep=1pt, parsep=0pt, topsep=2pt, label=\arabic*.]
        \item \texttt{States Description} from latest state evolution iteration.
        \item \texttt{execute\_rules} function template and requirements.
    \end{enumerate}

    \vspace{0.3em}
    \hrule
    \vspace{0.3em}

    \textbf{\textsf{Part 2: Reasoning Mode}} (one of three)
    \begin{enumerate}[leftmargin=*, itemsep=2pt, parsep=0pt, topsep=2pt, label=\Alph*.]
        \item \textbf{Exploration} \\
        \textit{Input:} none. \\
        \textit{Action:} propose new designs from scratch.

        \item \textbf{Diagnosis} \\
        \textit{Input:} one prior design and its performance report. \\
        \textit{Action:} locate underperforming rules and revise them.

        \item \textbf{Integration} \\
        \textit{Input:} two prior designs and their performance reports. \\
        \textit{Action:} combine effective rules across the two designs.
    \end{enumerate}

    \vspace{0.3em}
    \hrule
    \vspace{0.3em}

    \textbf{\textsf{Part 3: Required LLM Output}}
    \begin{enumerate}[leftmargin=*, itemsep=1pt, parsep=0pt, topsep=2pt, label=\arabic*.]
        \item \textbf{Design insights:} overall design principles.
        \item \textbf{State-space partition:} conditions that split the input space into disjoint regions.
        \item \textbf{Rule specifications:} each rule's motivation, condition, action, and priority.
        \item \textbf{Code implementation:} complete \texttt{execute\_rules} function.
    \end{enumerate}
    \end{tcolorbox}
    \caption{Prompt template for Rule Evolution.}
    \label{fig:unified_prompt}
\end{figure}

\section{Prompts for State Evolution}
\label{sec:state_evolution_prompts}

\subsection{Prompt Templates}
The state evolution prompt consists of three parts: task context, stage-specific feedback and instructions, and required output.
The task context and output requirements are shared across initialization and refinement.
We summarize the prompt structure below.

\paragraph{Part 1: Task Context.}
The prompt supplies the available \texttt{get\_metrics} API and the code template for implementing \texttt{get\_states}.
The LLM specifies how to retrieve and transform the available metrics into states for subsequent rule evolution.

\paragraph{Part 2: Feedback and Instructions.}
\begin{itemize}[leftmargin=*]
    \item \textbf{Initialization:}
    No correlation history is available. The LLM is instructed to propose initial state definitions using the available metrics API, exploring different metric configurations and state transformations.
    \item \textbf{Refinement:}
    The prompt supplies the complete accumulated \texttt{Correlation Record}, including target metrics, state definitions, pooled correlation coefficients, and case-specific coefficients with their case identifiers.
    The LLM is instructed to compare the intended role of each state with its observed relationships to the targets and refine or replace inadequate definitions, for example by adjusting calculation windows or using alternative aggregation and transformation methods.
\end{itemize}

\paragraph{Part 3: Required Output.}
The prompt requests a structured output in the following order:
\begin{enumerate}[leftmargin=*]
    \item \textbf{Design insights:} the overall design principles and their rationale.
    \item \textbf{State definitions:} each state's motivation, required metrics, sampling intervals, history windows, and aggregation or transformation methods.
    \item \textbf{Code implementation:} the complete \texttt{get\_states} function using the supplied template.
    \item \textbf{State summary:} a summary of the state definitions for the subsequent rule evolution prompt.
\end{enumerate}

\begin{figure}
    \centering
    \begin{tcolorbox}[
        colback=gray!5,
        colframe=black,
        title=\textbf{States Evolution Prompt},
        fonttitle=\bfseries,
        boxrule=0.8pt,
        arc=2mm,
        left=4pt, right=4pt, top=4pt, bottom=4pt
    ]
    \small
    \textbf{\textsf{Part 1: Task Description}}: Metrics API; code template.

    \vspace{0.3em}
    \hrule
    \vspace{0.3em}

    \textbf{\textsf{Part 2: State Correlation Record}}
    \begin{tcolorbox}[colback=white, boxrule=0.5pt, sharp corners, left=1pt, right=1pt, top=1pt, bottom=1pt]
    \scriptsize
    \textbf{Target Telemetry Metric:} \texttt{[Frame\_Delay]}
    \begin{enumerate}[leftmargin=1.5em, itemsep=0pt, label=\arabic*.]
        \item \texttt{avg\_delay\_50ms}: \quad $0.85$, \quad \texttt{Code}
        \item \texttt{loss\_burst\_1s}: \quad $0.72$, \quad \texttt{Code}
        \item \texttt{bwe\_diff\_1s}: \quad $0.70$, \quad \texttt{Code}
    \end{enumerate}
    \textbf{Target Telemetry Metric:} \texttt{[Video\_BitRate]}

    \ldots
    \end{tcolorbox}
    Identify states most predictive of performance issues and network conditions.

    \vspace{0.3em}
    \hrule
    \vspace{0.3em}

    \textbf{\textsf{Part 3: Required LLM Output}}
    \begin{enumerate}[leftmargin=*, itemsep=0pt, topsep=2pt, label=\arabic*.]
        \item \textbf{Design insights:} overall design principles.
        \item \textbf{State definitions:} each state's motivation, required metrics, sampling intervals, history windows, and aggregation or transformation methods.
        \item \textbf{Code implementation:} complete \texttt{get\_states} function.
        \item \textbf{State summary:} input for the Rule Evolution prompt.
    \end{enumerate}
    \end{tcolorbox}
    \caption{Prompt template for State Evolution.}
    \label{fig:states_prompt}
\end{figure}

\section{Online RL Setup}
\label{sec:online_rl}

\begin{table}
    \centering
    \begin{tabular}{c|c}
        \hline
        \textbf{Hyperparameter} & \textbf{Value} \\
        \hline
        Learning Rate & 5e-5 \\
        Batch Size & 512 \\
        Gradient Steps & 500 \\
        Replay Buffer Size & 1e6 \\
        Init. Entropy Coefficient & 0.5 \\
        GRU Hidden Size & 32 \\
        Num Parallel Workers & 8 \\
        Optimizer & Adam \\
        \hline
    \end{tabular}
    \caption{Online RL hyperparameters. All unspecified hyperparameters follow the default settings of Stable Baselines3.}
    \label{tab:sac_params}
\end{table}

For a fair comparison with \llmcc, we train an online RL baseline directly on our testbed VMs. Following prior work~\cite{mowgli}, we implement Soft Actor--Critic (SAC)~\cite{sac}, a state-of-the-art off-policy RL algorithm, using Stable Baselines3~\cite{sb3} with the modified hyperparameters shown in Table~\ref{tab:sac_params}.
Excluding the test traces, we use 1,800 of the remaining traces for training and 600 for validation.
The input state consists of all metrics listed in Table~\ref{tab:metric_pool}. Each metric is sampled every 50~ms and aggregated over a 1-second sliding window. All state features are normalized by their respective scales: throughput by 1~Mbps, delay by 150~ms, and time by 10~ms.
We define the reward function to align with our QoE objective:
\[
R = \alpha \cdot \frac{\mathit{throughput}}{1~\mathrm{Mbps}} - \beta \cdot \frac{\mathit{delay}}{150~\mathrm{ms}} - \gamma \cdot \mathit{loss\ ratio}
\]
where $\alpha$, $\beta$, and $\gamma$ use the same values as in our QoE definition (Equation~\ref{equ:qoe_score}).
We conduct 10 training runs with different random seeds and report final results using the model that achieves the best performance on the test set.